\documentclass[10pt,twocolumn,letterpaper]{article}
\usepackage[pagenumbers]{humaradar}
\usepackage{microtype}
\usepackage[pagebackref,breaklinks,colorlinks,allcolors=blue]{hyperref}
\newcommand{\nBenchmarkSubjects}{3}
\newcommand{\fc}{\ensuremath{28.5\,\mathrm{GHz}}}
\newcommand{\nistdisclaimer}{}
\def\NISTversion{2}
\def\confYear{2027}
\title{HumaRadar: A High-Fidelity Differentiable\\ Millimeter-Wave Radar Simulator for Human Sensing}
\author{
Runnan Si\textsuperscript{1},
Raied Caromi\textsuperscript{2},
Samuel Berweger\textsuperscript{2},
Jelena Senic\textsuperscript{2},
Camillo Gentile\textsuperscript{2},\\
Longfei Shangguan\textsuperscript{3},
Kyle Jamieson\textsuperscript{4},
Zhenlin An\textsuperscript{1}
\\[0.5em]
\textsuperscript{1}University of Georgia \qquad
\textsuperscript{2}National Institute of Standards and Technology (NIST)\\
\textsuperscript{3}University of Pittsburgh \qquad
\textsuperscript{4}Princeton University
}
\hypersetup{pdftitle={HumaRadar: A High-Fidelity Differentiable Millimeter-Wave Radar Simulator for Human Sensing},pdfauthor={Runnan Si, Raied Caromi, Samuel Berweger, Jelena Senic, Camillo Gentile, Longfei Shangguan, Kyle Jamieson, Zhenlin An}}

\begin{document}
\maketitle
\begingroup
\renewcommand{\thefootnote}{}
\makeatletter
\long\def\@makefntext#1{\noindent#1}
\makeatother
\begin{NoHyper}
\footnotetext{Certain commercial equipment, instruments, and software are identified in this paper to specify the experimental procedure adequately. Such identification does not imply recommendation or endorsement by the National Institute of Standards and Technology (NIST), nor does it imply that the products identified are necessarily the best available for the purpose.}
\end{NoHyper}
\endgroup

\begin{abstract}
Millimeter-wave (mmWave) radar enables reliable human sensing in settings where camera use is constrained by limited visibility or privacy concerns. However, collecting high-resolution radar data requires expensive, complex hardware, making large-scale acquisition challenging. Simulation offers a scalable way to address this shortage, but its fidelity depends on accurate modeling and calibration with high-quality real measurements. The National Institute of Standards and Technology (NIST) developed a bistatic radar platform with $64$ transmit and $256$ receive antennas and collected two high-resolution human sensing datasets. To our knowledge, its physical receive array is the largest publicly reported for such datasets, with approximately $5.3$ times the previous maximum antenna count. Using these datasets, we develop HumaRadar, a high-fidelity, physics-inspired and differentiable mmWave radar simulator that can accurately synthesize radar signals for large antenna arrays. To reproduce both the spatial structure and strength of human reflections, we introduce a calibration strategy that optimizes regional material parameters by jointly matching simulated and measured spatial heatmaps and echo energy. Cross-subject evaluation on the Walking and Gesture datasets shows that HumaRadar improves average heatmap correlation by $7.6\,\%$ and $16.8\,\%$, respectively, while reducing absolute echo energy error by $8.3\,\%$ and $16.8\,\%$ over the strongest evaluated baselines. Demo videos and more technical details are in supplementary materials.  Project repository: \url{https://github.com/Pervasive-Intelligence-Lab/humaradar-project}.
\end{abstract}

\section{Introduction}
\label{sec:introduction}

Millimeter-wave (mmWave) radar is promising for privacy-preserving sensing under low light and even smoke conditions~\cite{harlow2024newwave,balanis2012advanced,chen2022mmbody}. These advantages have enabled applications in autonomous driving~\cite{palffy2022vod,bang2024radardistill}, robotics~\cite{picazo2023waveslam}, healthcare~\cite{mukherjee2024animating}, and human motion sensing, including pose estimation~\cite{ho2024rtpose,fan2026m4human}, mesh reconstruction~\cite{xue2021mmmesh,fan2026m4human}, and activity and gesture recognition~\cite{wang2024xrf55,deng2024g3r}. State-of-the-art mmWave human sensing systems increasingly rely on neural networks trained on large and diverse radar datasets~\cite{xue2023towards,wang2024xrf55}. However, collecting such datasets faces three major challenges.
\begin{figure}[!t]
\centering
\includegraphics[width=\linewidth]{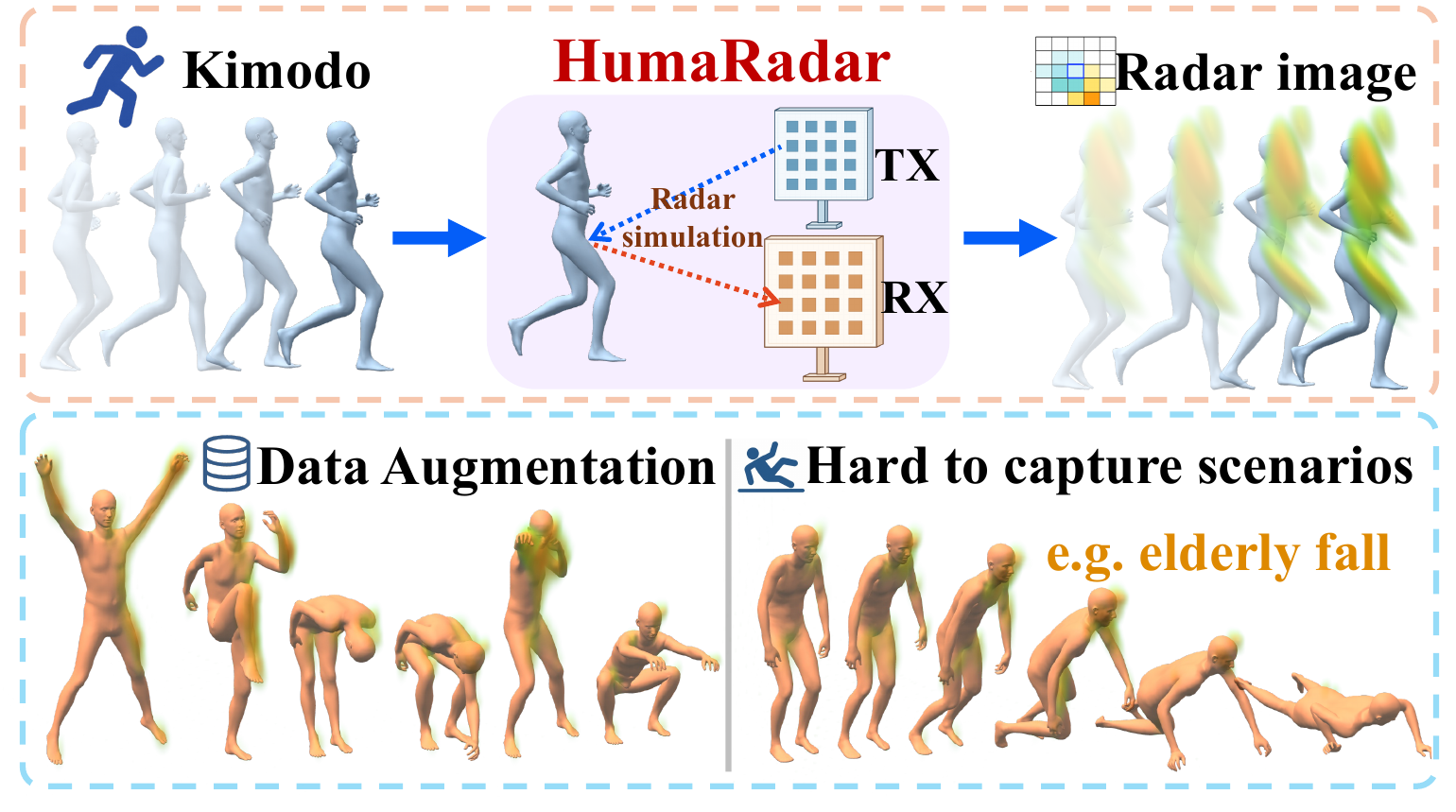}\vspace{-4mm}
\caption{\textbf{Overview of HumaRadar.} HumaRadar is a high-fidelity mmWave radar simulator that generates high-quality human radar images. It supports scalable data augmentation and simulation of hard-to-capture scenarios. TX: transmitter; RX: receiver.}\vspace{-5mm}
\label{fig:teaser}
\end{figure}

\noindent$\bullet$ \textbf{Scale and diversity.} Collecting radar data across diverse subjects, body shapes, motions, viewpoints, and radar configurations is costly and time-consuming~\cite{ahuja2021vid2doppler,xue2023towards}.

\noindent$\bullet$ \textbf{Fine-grained annotation.} Obtaining ground truth data such as three-dimensional (3D) human meshes and pose is difficult and expensive, often requiring costly motion capture systems~\cite{fan2026m4human,guo2026dghmesh}.

\noindent$\bullet$ \textbf{Rare or unsafe motions.} Some important events, such as falls, are rare or difficult to capture safely at scale~\cite{martinez2019upfall}.

A radar simulator offers a scalable way to overcome these challenges by generating reflection radar data for human motions and sensing configurations that are difficult to cover through large-scale real-world collection~\cite{vishwakarma2022simhumalator,xue2023towards}. Given a human motion sequence and a radar configuration, a high-fidelity radar simulator can synthesize the corresponding radar signals. These signals can be paired with the human motion labels used for downstream sensing tasks.

Existing mmWave radar simulators have evolved through three stages, yet each still faces important fidelity limitations. \textit{(1) Fixed physical models} use predefined human reflection properties without calibration from real measurements~\cite{zheng2026hermes}, resulting in a persistent sim-to-real gap. \textit{(2) Learned correction methods} improve fidelity by adjusting simulated radar outputs or intermediate propagation representations~\cite{xue2023towards,chen2023rfgenesis}, but leave the underlying human reflection model unchanged, limiting fidelity and generalization. \textit{(3) Learnable physical models} more recently use expressive neural reflection models or models based on a bidirectional reflectance distribution function (BRDF) whose parameters can be calibrated from measurements~\cite{xiong2026hybridsim}. However, such models are harder to calibrate, and existing supervision such as range--Doppler maps provides only range and radial velocity information, making it difficult to associate measured reflections with specific body surface regions.

Developing and evaluating a high-fidelity radar simulator also requires high-resolution real-world measurements that can reveal fine-grained human reflections. However, most existing human sensing datasets are collected using commercial radars with relatively small arrays, often with only 3 transmit and 4 receive antennas~\cite{yang2023mmfi}, limiting their spatial resolution for distinguishing reflections across the human body. NIST developed a high-resolution bistatic radar platform with 64 transmit and 256 receive antennas and conducted the measurement campaigns to collect paired radar measurements and dynamic human meshes. To our knowledge, its physical receive array is the largest among publicly reported mmWave human sensing datasets, with approximately $5.3$ times as many receive elements as mmBody~\cite{chen2022mmbody}, and enables much better radar imaging.

Using these datasets, the University of Georgia led the development and evaluation of HumaRadar in collaboration with NIST. HumaRadar is a high-fidelity, physics-inspired and differentiable mmWave radar simulator for dynamic human meshes. Its key idea is to make the human reflection model itself learnable: rather than relying on fixed material properties or correcting simulated outputs, HumaRadar directly learns regional surface properties that govern how the human body reflects and scatters radar signals. The resulting simulator generates radar responses for the antenna array that can support different beamforming and signal processing pipelines for downstream sensing tasks.

HumaRadar incorporates two key designs. \textit{First, we develop a compact learnable physical reflection model} that combines classical specular reflection and scattering from rough surfaces, using only a small set of regional parameters to control reflection strength, surface roughness, and scattering directionality. This provides an efficient and interpretable representation of complex human reflections while remaining fully differentiable. \textit{Second, we introduce spatially resolved calibration using 3D radar heatmaps.} We directly beamform measured and simulated array responses into 3D space, obtaining the reflection intensity at each spatial location, and use these heatmaps together with regional echo energy as supervision. Compared with range--Doppler representations, this spatial supervision provides a more direct correspondence between measured echoes and body surface regions, enabling more fine-grained calibration of human reflection properties.

Additionally, HumaRadar models human radar responses across all four polarization channels, which are largely unexplored in prior human radar simulators due to the lack of corresponding measurement data. Leveraging the measurements across four polarizations in our dataset, we introduce a learnable polarization parameter to model how human surfaces alter the polarization state of reflected electromagnetic waves. Since polarization is a fundamental property of electromagnetic propagation, this capability provides a more complete characterization of human scattering and can offer complementary cues for downstream sensing, as also reflected by the improvement observed in our pose estimation experiments.

We use two datasets collected on the NIST radar testbed with a large antenna array to evaluate HumaRadar against four state-of-the-art radar simulators. Across the Walking and Gesture datasets, HumaRadar improves spatial echo energy correlation by 3.4\,\% and 13.9\,\%, respectively, and improves average radar heatmap correlation by 7.6\,\% and 16.8\,\% over the strongest baselines. It also reduces absolute echo energy error by 8.3\,\% and 16.8\,\%, demonstrating more accurate reproduction of both the strength and spatial distribution of real human radar reflections. Finally, we show that HumaRadar can generate synthetic radar--human data that improves training of downstream sensing models, while integrating with generative human models to synthesize diverse body shapes and motions that are difficult to capture in the real world. Our contributions are threefold:
\begin{itemize}[leftmargin=*,nosep]
\item We propose HumaRadar, a new physics-inspired and differentiable mmWave radar simulator that accurately generates radar signals for large antenna arrays and spatial radar images.
\item We adapt classical physical optics, Fresnel reflection, and Beckmann scattering models to fine-grained human surfaces and make them differentiable and learnable, enabling direct calibration from real radar measurements.
\item NIST developed a large-scale radar testbed and collected two high-resolution human sensing datasets, which we use to demonstrate consistent improvements over state-of-the-art simulators.
\end{itemize}

\begin{figure*}[t]
\centering
\includegraphics[width=\linewidth]{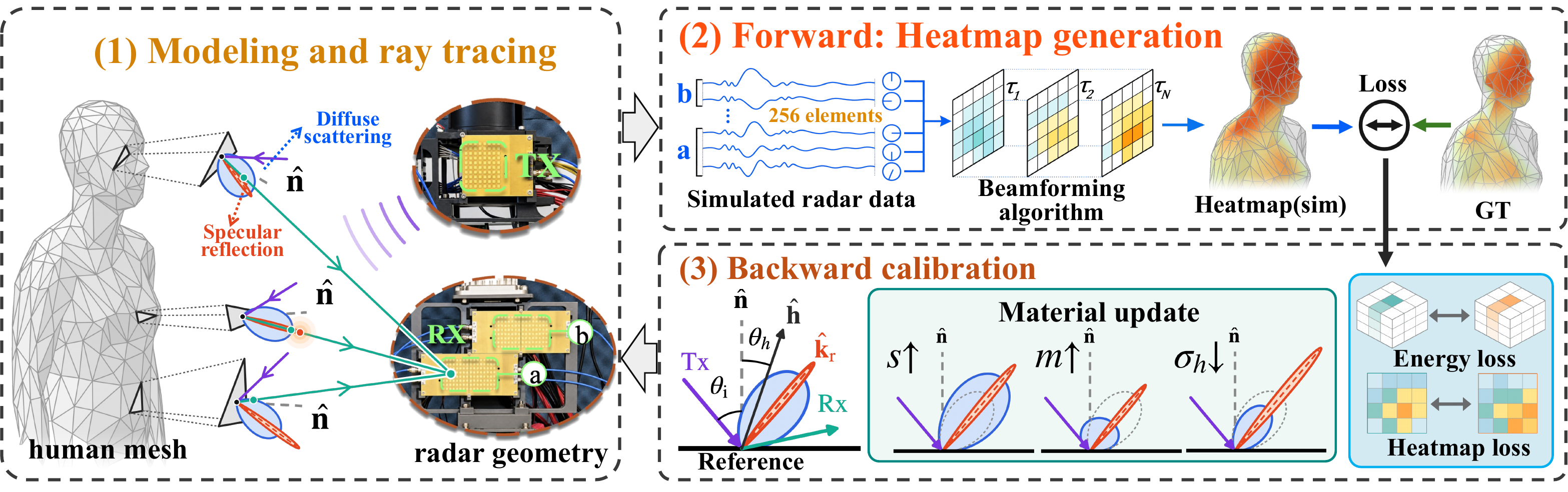}\vspace{-2mm}
\caption{\textbf{HumaRadar overview.} HumaRadar forms a differentiable simulation--calibration loop that learns human reflection properties from real radar measurements. \textbf{(1) Modeling and ray tracing.} Given a 3D human mesh and radar geometry, HumaRadar constructs TX--surface--RX propagation paths and models human reflection using learnable specular reflection and diffuse scattering. \textbf{(2) Forward heatmap generation.} The simulated data from the receive elements are processed by beamforming across multiple delay bins to reconstruct spatial radar heatmaps. \textbf{(3) Backward calibration.} Heatmap and echo energy losses are backpropagated to update the regional material parameters. Multiple learnable parameters control reflection strength, specular--diffuse energy allocation, and diffuse angular spread, respectively. GT: ground truth.}\vspace{-3mm}
\label{fig:pipeline}
\end{figure*}

\section{Related Work}
\label{sec:related-work}
Existing human radar simulators differ mainly in how they model human reflections and calibrate them to real measurements.
\noindent\textit{(1) Fixed-form physical reflection models.} Many radar simulators use fixed-form reflection models, including ray tracing based on geometrical optics (GO)~\cite{balanis2012advanced,hoydis2023sionna,xue2023towards} and scattering based on physical optics (PO)~\cite{knott1993radar,zheng2026hermes,chen2023rfgenesis}. While PO generally provides more accurate radar scattering than GO modeling of individual rays, both rely on prescribed reflection properties and therefore suffer from a sim-to-real gap when applied to real human surfaces.
\noindent\textit{(2) Learned correction of simulated responses.} Existing learning-based methods mainly apply two types of correction. \textit{First}, mmGPE~\cite{xue2023towards} learns a neural mapping from simulated to measured radar heatmaps. \textit{Second}, RF-Genesis~\cite{chen2023rfgenesis} refines intermediate propagation representations before signal synthesis. However, these methods leave the underlying human reflection model unchanged, so residual model mismatch can persist; moreover, learned corrections may generalize poorly to unseen subjects, motions, or sensing configurations, limiting simulation fidelity.
\noindent\textit{(3) Learnable physical reflection models.} Recently HybridSim~\cite{xiong2026hybridsim} combines a microfacet BRDF~\cite{cook1982reflectance,walter2007microfacet} with a neural representation to predict spatially varying material properties, offering flexible but less directly interpretable parameterization. In contrast, HumaRadar uses a compact set of physically interpretable regional parameters within explicit reflection and scattering models. HybridSim further calibrates these properties using range--Doppler heatmaps, where reflections from different body regions can overlap at similar ranges and radial velocities. HumaRadar instead uses spatial radar heatmaps together with echo energy, providing more direct supervision to calibrate the locations and strengths of reflections from individual body regions.

\vspace{-1mm}
\section{Method}
\label{sec:method}
\textbf{Overview.} As shown in Fig.~\ref{fig:pipeline}, HumaRadar forms a differentiable simulation--calibration loop for modeling human mmWave reflections. Starting from a 3D human mesh and radar geometry, the simulator first determines propagation paths between the transmitter (TX), human surface, and receiver (RX) and computes specular and diffuse responses on the human surface. The resulting contributions are aggregated into radar signals and converted into spatial heatmaps through beamforming over multiple delay bins. During calibration, simulated and measured responses are compared using spatial heatmap and echo energy objectives, and the resulting errors are backpropagated through the simulator to optimize regional material parameters.

\subsection{Dense Surface Path Tracing}
\label{sec:ray-tracing}

Conventional forward ray tracing launches rays from the TX and recursively traces their reflections and scattering through multiple bounces. For diffuse human scattering, each surface interaction can radiate energy over many directions, requiring dense angular ray sampling to capture the energy reaching the RX; this is computationally expensive and may still miss valid paths when the sampling is insufficient. \textit{HumaRadar instead shifts dense sampling from the propagation space to the human surface.} We densely subdivide the Momentum Human Rig (MHR) mesh~\cite{ferguson2025mhr} into small triangular patches and directly connect each patch center to the TX and RX, discarding paths occluded by other body parts. For every visible TX--patch--RX connection, our reflection model explicitly evaluates both specular reflection and diffuse scattering toward the RX. \textit{By densely sampling the human surface and directly constructing paths to the RX, HumaRadar avoids expensive directional ray shooting while reducing the risk of missing valid human scattering paths.}

\subsection{Human Reflection Model}
\label{sec:method-scattering}
\begin{figure}[t]
\centering
\includegraphics[width=\linewidth]{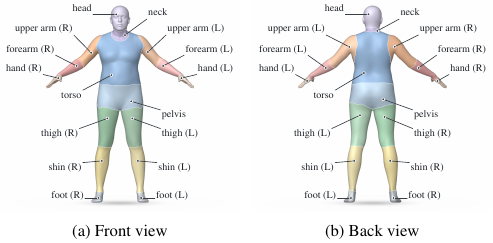}\vspace{-3mm}
\caption{\textbf{Body partition into 16 material regions.} (a) Front view. (b) Back view. Each region shares one set of learnable material parameters; L and R denote the subject's left and right sides.}
\label{fig:body-parts}
\vspace{-5mm}
\end{figure}

Human radar returns arise from \textit{specular reflection and diffuse scattering}, whose strengths and angular distributions depend on the effective material and surface properties of the human body~\cite{beckmann1963scattering,christ2025skin}. Importantly, these properties are spatially nonuniform: mmWave measurements have shown that reflection characteristics vary across anatomical sites~\cite{christ2025skin}. Yet such regional properties are generally unknown and difficult to measure directly. \textit{We therefore model human reflection as a spatially varying, learnable physical process.} Following the common practice of representing the human body using anatomical segments~\cite{deleva1996adjustments}, we partition the MHR mesh into 16 coarse body regions (Fig.~\ref{fig:body-parts}), chosen to separate major anatomical parts while keeping the number of learnable parameters tractable. Each region shares three learnable parameters controlling reflection strength, surface roughness, and diffuse scattering directionality.

\noindent\textbf{Specular reflection.} We model specular reflection using PO~\cite{knott1993radar,balanis2012advanced}. PO models how an incoming radar wave excites a smooth surface and how that surface reflects the wave. It approximates this interaction using surface currents, with details provided in the appendix. For each patch \(n\), this gives a reference complex response \(a_n^{\mathrm{PO}}\), which describes the amplitude and local reflection phase of the patch’s specular contribution toward the RX.

However, the simulated reflection energy may differ from the measured energy. To reduce this gap, we introduce two learnable regional parameters to calibrate the response against real measurements. The parameter $s_r$ controls regional reflection power, with larger values producing a stronger response. The parameter $\sigma_{h,r}$ controls the roughness and determines the amplitude attenuation factor $\chi_n(\sigma_{h,r})\in[0,1]$~\cite{beckmann1963scattering}, with its definition in the appendix. Greater roughness reduces this factor and weakens the specular response. For patch $n$ in region $r$, we apply these adjustments as
\begin{equation}
a_n^{\mathrm{spec}}=\sqrt{s_r}\,\chi_n(\sigma_{h,r})\,a_n^{\mathrm{PO}}.
\label{eq:specular-response}
\end{equation}
These two parameters make our PO reflection model learnable. During calibration, we update them using real measurements so that the simulated echo energy more closely matches the measured energy. This lets the model adapt reflection strength across body regions while retaining the physical structure of PO.

\begin{figure*}[!t]
\centering
\begin{subfigure}[t]{0.494\textwidth}
\centering
\includegraphics[width=\linewidth]{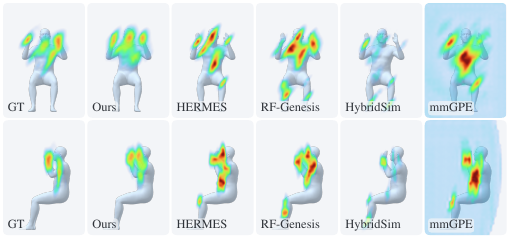}
\caption{Gesture}
\label{fig:baseline-heatmaps-gesture}
\end{subfigure}\hfill
\begin{subfigure}[t]{0.494\textwidth}
\centering
\includegraphics[width=\linewidth]{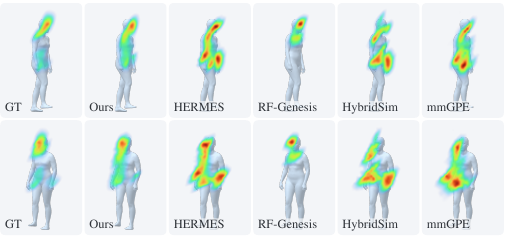}
\caption{Walking}
\label{fig:baseline-heatmaps-walking}
\end{subfigure}\vspace{-4mm}
\caption{\textbf{Radar heatmap comparison with baselines.} Measured (ground truth, GT) and simulated heatmaps are overlaid on the human meshes for gesture examples (a) and walking examples (b).}
\label{fig:baseline-heatmaps}
\end{figure*}

\noindent\textbf{Diffuse scattering.} Fine surface irregularities cause part of the reflected energy to deviate from the ideal mirror direction and spread into the surrounding space~\cite{beckmann1963scattering}. Explicitly reconstructing such fine surface geometry is impractical, so we adopt a microfacet model~\cite{cook1982reflectance}. Specifically, each surface patch is treated as a collection of many locally smooth microfacets whose surface normals vary around the patch normal. Each microfacet behaves approximately as a small specular reflector. Depending on its orientation, it redirects the incident wave toward a different outgoing direction. The combined contributions of many differently oriented microfacets therefore form a diffuse scattering lobe rather than a single reflection in the mirror direction.

We model the distribution of microfacet orientations using a Beckmann distribution~\cite{walter2007microfacet}. Its regional surface slope parameter $m_r$ controls how broadly the microfacet normals are distributed. A smaller $m_r$ concentrates the facet orientations around the macroscopic surface normal, producing a narrower scattering lobe near the mirror direction. A larger $m_r$ allows a wider range of facet orientations and therefore spreads the reflected energy over a broader angular region. For each patch $n$, we use this model to compute the reference power $P_n^{\mathrm{micro}}(m_r)$ scattered toward the RX. The detailed formulation of this reference power is provided in the appendix.

Based on this reference power, the complex diffuse response of patch $n$ in region $r$ is
\begin{equation}
a_n^{\mathrm{diff}}
=
\sqrt{
s_r\left[1-\chi_n^2(\sigma_{h,r})\right]
P_n^{\mathrm{micro}}(m_r)
}\,\mathrm{e}^{\mathrm{j}\phi_n},
\label{eq:diffuse-response}
\end{equation}
where the square root converts power to amplitude, and $\phi_n\sim\mathcal{U}[0,2\pi)$ approximates the unknown scattering phase~\cite{pascualgarcia2016importance}. The phase $\phi_n$ is sampled once for each surface patch and kept fixed throughout the motion sequence.

The parameters $s_r$ and $\sigma_{h,r}$ are shared with the specular reflection model. The reflection strength parameter $s_r$ scales the overall reflected power and therefore affects both the specular and diffuse components. The roughness parameter $\sigma_{h,r}$ controls the energy allocation between the two components through the complementary weights $\chi_n^2(\sigma_{h,r})$ and $1-\chi_n^2(\sigma_{h,r})$. Greater roughness reduces the specular contribution while increasing the diffuse contribution. In contrast, $m_r$ is specific to the diffuse scattering model and controls its angular spread: smaller values concentrate scattering near the mirror direction, whereas larger values distribute energy over a wider range of directions (Fig.~\ref{fig:pipeline}, lower left). During calibration, these regional parameters are learned from real radar measurements, allowing the simulated reflection strength, specular--diffuse energy allocation, and diffuse directionality to adapt across body regions.

\noindent\textbf{Combined response.} We sum the specular and diffuse components to obtain the total complex response of patch $n$,
\begin{equation}
a_n=a_n^{\mathrm{spec}}+a_n^{\mathrm{diff}}.
\label{eq:reflection-components}
\end{equation}
We use $a_n$ to generate radar signals and calibrate the regional material parameters against real measurements. We consider vertical (V) and horizontal (H) polarizations of the electric field, which yield four combinations at the TX and RX. Accordingly, $a_n$ can be extended to a $2\times2$ matrix representing these four polarization responses. We compare these responses with real measurements in the experiments, with detailed modeling and implementation provided in the appendix.

\subsection{Forward Radar Signal Generation}
\label{sec:method-synthesis}

The reflection model provides the complex response of each visible human surface patch toward a receive element. For receive element $e$, we denote the set of patches with an unoccluded TX--patch--RX path as $\mathcal{V}_e$. For each visible patch $n\in\mathcal{V}_e$, the total propagation distance $d_{n,e}$ determines both its propagation delay and carrier phase shift,
\begin{subequations}\label{eq:propagation-delay-phase}
\begin{align}
\tau_{n,e}&=\frac{d_{n,e}}{c},\label{eq:propagation-delay}\\
\psi_{n,e}&=-\frac{2\pi}{\lambda}d_{n,e},\label{eq:carrier-phase}
\end{align}
\end{subequations}
where $c$ is the speed of light and $\lambda$ is the radar wavelength. We denote the complex reflection response of patch $n$ toward receive element $e$ as $a_{n,e}$.

The received complex signal at element $e$ is obtained by coherently summing the contributions from all visible patches,
\begin{equation}
X_e(\tau)
=
\sum_{n\in\mathcal{V}_e}
a_{n,e}\mathrm{e}^{\mathrm{j}\psi_{n,e}}
\Pi\!\left(\tau-\tau_{n,e}\right),
\label{eq:received-signal}
\end{equation}
where $\Pi(\cdot)$ denotes the response kernel in the delay domain. The term $\mathrm{e}^{\mathrm{j}\psi_{n,e}}$ accounts for the phase accumulated during propagation along the TX–patch–RX path, while $\Pi(\tau-\tau_{n,e})$ places the corresponding echo at its propagation delay. Because the patch responses are complex-valued, echoes overlapping at the same delay combine according to both their amplitudes and phases. Evaluating Eq.~\ref{eq:received-signal} for all receive elements produces the radar response across all antennas for one frame. Repeating the same process over the human motion sequence yields the full simulated complex radar signal, which is then used for beamforming and spatial heatmap reconstruction.

\begin{table*}[!t]
  \caption{\textbf{Cross-subject comparison and ablations.} RD denotes range--Doppler; DAS, delay-and-sum; MUSIC, multiple signal classification; MAE, mean absolute error. Energy MAE is unavailable for RF-Genesis and mmGPE. One material uses one material shared across the body; Without calibration uses untrained parameters; Range--Doppler loss uses range--Doppler supervision.}\vspace{-3mm}
  \label{tab:simulator-comparison}
  \centering
  \footnotesize
  \setlength{\tabcolsep}{2pt}
  \renewcommand{\arraystretch}{1.12}
  \begin{tabular*}{\textwidth}{@{\hspace{4pt}\extracolsep{\fill}}lccccccc@{\hspace{12pt}}ccccccc@{}}
    \toprule
    & \multicolumn{7}{c}{\textbf{Walking}} & \multicolumn{7}{c}{\textbf{Gesture}}\\
    \cmidrule(lr){2-8}\cmidrule(lr){9-15}
    & \multicolumn{2}{c}{Cell energy} & \multicolumn{2}{c}{DAS corr.\,$\uparrow$}
    & \multicolumn{2}{c}{MUSIC corr.\,$\uparrow$} & RD
    & \multicolumn{2}{c}{Cell energy} & \multicolumn{2}{c}{DAS corr.\,$\uparrow$}
    & \multicolumn{2}{c}{MUSIC corr.\,$\uparrow$} & RD\\
    \cmidrule(lr){2-3}\cmidrule(lr){4-5}\cmidrule(lr){6-7}\cmidrule(lr){8-8}
    \cmidrule(lr){9-10}\cmidrule(lr){11-12}\cmidrule(lr){13-14}\cmidrule(lr){15-15}
    Method & Corr.\,$\uparrow$ & MAE (dB)\,$\downarrow$ & Front & Side & Front & Side & Corr.\,$\uparrow$
      & Corr.\,$\uparrow$ & MAE (dB)\,$\downarrow$ & Front & Side & Front & Side & Corr.\,$\uparrow$\\
    \midrule
    Noise Ref & 0.044 & -- & 0.072 & 0.111 & 0.000 & 0.000 & 0.005 & $-0.013$ & -- & 0.039 & 0.021 & 0.000 & 0.000 & 0.001\\
    \cmidrule(l{4pt}r{4pt}){1-15}
    mmGPE & 0.722 & -- & 0.735 & 0.795 & 0.480 & 0.560 & 0.327 & 0.545 & -- & 0.521 & 0.525 & 0.302 & 0.335 & 0.204\\
    RF-Genesis & 0.763 & -- & 0.781 & 0.823 & 0.539 & 0.600 & 0.380 & 0.664 & -- & 0.681 & 0.700 & 0.476 & 0.559 & 0.243\\
    HERMES & 0.756 & 3.98 & 0.798 & 0.832 & 0.619 & 0.690 & 0.362 & 0.651 & 4.81 & 0.651 & 0.661 & 0.494 & 0.531 & 0.252\\
    HybridSim & 0.738 & 4.29 & 0.761 & 0.812 & 0.586 & 0.672 & 0.364 & 0.573 & 4.59 & 0.531 & 0.617 & 0.338 & 0.473 & 0.237\\
    \textbf{HumaRadar (Ours)} & \textbf{0.789} & \textbf{3.65} & \textbf{0.846} & \textbf{0.864} & 0.681 & \textbf{0.772} & 0.404 & \textbf{0.756} & \textbf{3.82} & \textbf{0.801} & \textbf{0.783} & \textbf{0.600} & \textbf{0.638} & \textbf{0.270}\\
    \cmidrule(l{4pt}r{4pt}){1-15}
    \multicolumn{15}{@{}l}{Ablation}\\
    One material & 0.783 & 3.75 & 0.844 & 0.862 & \textbf{0.684} & 0.769 & 0.405 & 0.730 & 4.06 & 0.781 & 0.761 & 0.596 & 0.637 & 0.267\\
    Without calibration & 0.753 & 3.99 & 0.790 & 0.830 & 0.606 & 0.683 & 0.371 & 0.682 & 4.35 & 0.722 & 0.688 & 0.568 & 0.570 & 0.255\\
    Range--Doppler loss & 0.768 & 3.92 & 0.809 & 0.837 & 0.631 & 0.700 & \textbf{0.426} & 0.676 & 4.35 & 0.731 & 0.708 & 0.507 & 0.598 & 0.266\\
    \bottomrule
  \end{tabular*}
\end{table*}

\subsection{Material Calibration}
\label{sec:method-field}
The forward process described above allows us to generate simulated radar signals. However, a sim-to-real gap remains between these signals and real radar measurements. We therefore calibrate the simulator using real measurements to reduce this gap and make the simulated signals more consistent with the measured ones.

We calibrate the three regional material parameters of the human reflection model. The parameter $s_r$ controls reflection strength, $\sigma_{h,r}$ controls the energy balance between specular reflection and diffuse scattering, and $m_r$ controls the diffuse lobe width. HybridSim~\cite{xiong2026hybridsim} similarly calibrates material parameters, but uses range--Doppler heatmaps as supervision. These maps encode range and radial velocity without directly identifying the body part producing a reflection. For example, returns from a hand and a leg can overlap when their ranges and radial velocities are similar, making it difficult to determine which region's material parameters should be adjusted. We therefore calibrate these parameters by matching simulated and measured echo energy and spatial heatmaps. The echo energy constrains how strong the regional reflections should be, while the spatial heatmaps help locate the regions that need adjustment. For each paired human mesh and radar measurement, we generate a simulated response from the mesh. We then apply delay-and-sum (DAS) beamforming to the simulated and measured signals on the same 3D grid to construct the following two losses.

\noindent\textbf{(1) Echo energy loss.} We divide the space around the body into 12\,cm cells and sum the power obtained by DAS beamforming~\cite{vantrees2002optimum} within each cell intersecting the body. We compare the simulated and measured cell energies in decibels (dB) using correlation and mean absolute error (MAE),
\begin{equation}
\mathcal L_{\mathrm{energy}}=(1-\rho_E)+\mathrm{MAE}_E,
\label{eq:energy-loss}
\end{equation}
where $\rho_E$ is the Pearson correlation coefficient~\cite{pearson1895regression} between the simulated and measured cell energies in decibels. The term $\mathrm{MAE}_E$ is the numerical value of the MAE between corresponding cell energies, expressed in decibels.

\noindent \textbf{(2) Spatial heatmap loss.} We use DAS~\cite{vantrees2002optimum} beamforming to generate 3D heatmaps from simulated and measured signals. We project each heatmap onto the front and side planes and compare the corresponding projections using
\begin{equation}
\mathcal L_{\mathrm{heatmap}}=(1-\rho_{\mathrm{front}})+(1-\rho_{\mathrm{side}}),
\label{eq:heatmap-loss}
\end{equation}
where $\rho_{\mathrm{front}}$ and $\rho_{\mathrm{side}}$ are the Pearson correlation coefficients~\cite{pearson1895regression} between simulated and measured projections in the front and side views, respectively. The two terms encourage spatial agreement in both views.

\noindent\textbf{Total loss.} We add the echo energy loss and spatial heatmap loss to obtain the total loss,
\begin{equation}
\mathcal L_{\mathrm{total}}=\mathcal L_{\mathrm{energy}}+\mathcal L_{\mathrm{heatmap}}.
\label{eq:loss}
\end{equation}
We then update the regional material parameters $s_r$, $\sigma_{h,r}$ and $m_r$ through backpropagation to minimize the total loss. This encourages the simulated echo energy in each region and the spatial heatmaps to more closely match their measured counterparts.

\begin{table*}[!t]
  \caption{\textbf{Evaluation across four polarizations.} Metrics follow Table~\ref{tab:simulator-comparison}. Cross-subject evaluation uses one material model for the whole body fitted to VV/HH and a depolarization parameter fitted to training VH/HV measurements.}
  \label{tab:quad-polarimetric}\vspace{-3mm}
  \centering
  \footnotesize
  \setlength{\tabcolsep}{2pt}
  \renewcommand{\arraystretch}{1.15}
  \begin{tabular*}{\textwidth}{@{\hspace{4pt}\extracolsep{\fill}}lccccccc@{\hspace{12pt}}ccccccc@{}}
    \toprule
    & \multicolumn{7}{c}{\textbf{Walking}} & \multicolumn{7}{c}{\textbf{Gesture}}\\
    \cmidrule(lr){2-8}\cmidrule(lr){9-15}
    & \multicolumn{2}{c}{Cell energy} & \multicolumn{2}{c}{DAS corr.\,$\uparrow$}
    & \multicolumn{2}{c}{MUSIC corr.\,$\uparrow$} & RD
    & \multicolumn{2}{c}{Cell energy} & \multicolumn{2}{c}{DAS corr.\,$\uparrow$}
    & \multicolumn{2}{c}{MUSIC corr.\,$\uparrow$} & RD\\
    \cmidrule(lr){2-3}\cmidrule(lr){4-5}\cmidrule(lr){6-7}\cmidrule(lr){8-8}
    \cmidrule(lr){9-10}\cmidrule(lr){11-12}\cmidrule(lr){13-14}\cmidrule(lr){15-15}
    Channel & Corr.\,$\uparrow$ & MAE (dB)\,$\downarrow$ & Front & Side & Front & Side & Corr.\,$\uparrow$
      & Corr.\,$\uparrow$ & MAE (dB)\,$\downarrow$ & Front & Side & Front & Side & Corr.\,$\uparrow$\\
    \midrule
    VV & 0.783 & 3.76 & 0.844 & 0.862 & 0.683 & 0.768 & 0.407 & 0.730 & 4.09 & 0.789 & 0.770 & 0.594 & 0.644 & 0.267\\
    HH & 0.702 & 3.54 & 0.789 & 0.788 & 0.645 & 0.703 & 0.322 & 0.680 & 3.63 & 0.745 & 0.711 & 0.561 & 0.584 & 0.203\\
    VH & 0.418 & 3.40 & 0.510 & 0.512 & 0.414 & 0.396 & 0.228 & 0.285 & 3.69 & 0.434 & 0.302 & 0.402 & 0.275 & 0.104\\
    HV & 0.428 & 3.22 & 0.448 & 0.503 & 0.368 & 0.422 & 0.254 & 0.191 & 3.72 & 0.353 & 0.180 & 0.336 & 0.137 & 0.097\\
    \bottomrule
  \end{tabular*}\vspace{-3mm}
\end{table*}

\section{Benchmark Design}
\label{sec:implementation}
We describe the two datasets, four baselines and evaluation metrics used to assess how closely simulated radar responses match real measurements.

\subsection{Datasets}
\label{sec:dataset}
\noindent\textbf{Radar Platform.} The bistatic radar platform developed by NIST operates at \fc{} with 64 transmit and 256 receive antennas. The platform uses V and H polarizations to record raw complex radar signals in two co-polarized channels (VV and HH) and two cross-polarized channels (VH and HV), together with synchronized camera images and light detection and ranging (LiDAR) point clouds. NIST collected the Walking and Gesture datasets.
Details of the hardware setup and dataset contents are provided in the appendix.

\noindent\textbf{Data Processing}. We use SAM 3D Body~\cite{yang2026sam3dbody}\nistdisclaimer{} to reconstruct MHR human meshes~\cite{ferguson2025mhr} from the camera images. Since monocular images alone do not determine absolute scale and depth, we use LiDAR measurements to calibrate the body size and depth of each mesh. We then align the meshes with the radar coordinate system and pair them with the recorded radar signals. To assess label accuracy, we measure the distance from each LiDAR body point to the surface of the reconstructed human mesh. The mean distances are 1.35\,cm for Walking and 1.67\,cm for Gesture, with medians of 1.06\,cm and 0.97\,cm, respectively. These results demonstrate centimeter-level agreement between our mesh labels and the scanned body surfaces. Evaluation details and results by body region are provided in the appendix.

\noindent\textbf{Walking dataset.} The Walking dataset records \nBenchmarkSubjects{} subjects walking toward the TX. Each subject is recorded under nine TX--RX configurations with different bistatic angles, giving 27 sequences in total. Each case corresponds to one subject walking under one fixed radar configuration. Paired radar measurements and human meshes capture the walking motion from different viewing geometries, supporting evaluation of how these geometries affect human reflections.

\noindent\looseness=-1\textbf{Gesture dataset.} The Gesture dataset records 4 subjects, each completing 20 gesture or posture cases in a bistatic configuration with a fixed TX--RX angle. Each case corresponds to a particular gesture or posture, including 16 gestures involving both hands formed by combinations of upward, downward, leftward, and rightward hand movements, plus sitting still, standing still, sitting down, and standing up. This gives 80 sequences of paired radar measurements and dynamic human meshes, supporting evaluation of human reflections across different hand movements and body postures.

\subsection{Evaluation Metrics}
\label{sec:benchmark-metrics}
Prior radar simulation studies commonly evaluate heatmap similarity using image quality metrics such as peak signal-to-noise ratio (PSNR), structural similarity index (SSIM), and multiscale structural similarity (MS-SSIM). However, these global metrics can be dominated by the large background or noise floor regions of radar heatmaps, making them insensitive to errors in human reflections; prior works~\cite{xiong2026hybridsim,huang2025one} have also observed this limitation but have not addressed it. We provide a detailed analysis in the appendix. To more directly evaluate simulator fidelity, we therefore propose two new complementary measures: echo energy agreement to assess reflection strength, and spatial heatmap correlation to assess the spatial structure.

\noindent\textbf{Echo energy.} We assess whether simulated echoes match the spatial distribution and strength of measured echoes. We use Pearson correlation~\cite{pearson1895regression} to compare energy distributions and MAE to compare energy levels. To compute these metrics, we apply DAS~\cite{vantrees2002optimum} beamforming to both signals on the same 3D grid with 4\,cm voxels. We then sum the power within each 12\,cm cell intersecting the body and compare the simulated and measured cell energies in decibels. Higher correlation and lower MAE indicate better agreement.

\noindent\textbf{Spatial heatmaps.} We assess whether simulated heatmaps reproduce the spatial structure of measured human reflections. We use Pearson correlation to compare the simulated and measured heatmaps. To compute this metric, we apply DAS~\cite{vantrees2002optimum} and multiple signal classification (MUSIC)~\cite{schmidt1986multiple} beamforming to both signals and project the resulting 3D heatmaps into front and side views, taking the maximum along the depth and lateral axes, respectively. For each view, we compare corresponding pixel values in decibels within the projected body region. This gives four correlation scores, with higher values indicating better spatial agreement. We also report the correlation between simulated and measured range--Doppler (RD) heatmaps, where higher values indicate better agreement. A comparison of PSNR/SSIM and our current metrics against a reference containing only noise shows that our metrics better distinguish simulated human reflections from noise; details are provided in the appendix.

\vspace{-4mm}
\section{Experiments}
\label{sec:experiments}

\subsection{Cross-Subject Evaluation}
\label{sec:exp-simulator-comparison}
\begin{figure}[t]
\centering
\includegraphics[width=\linewidth]{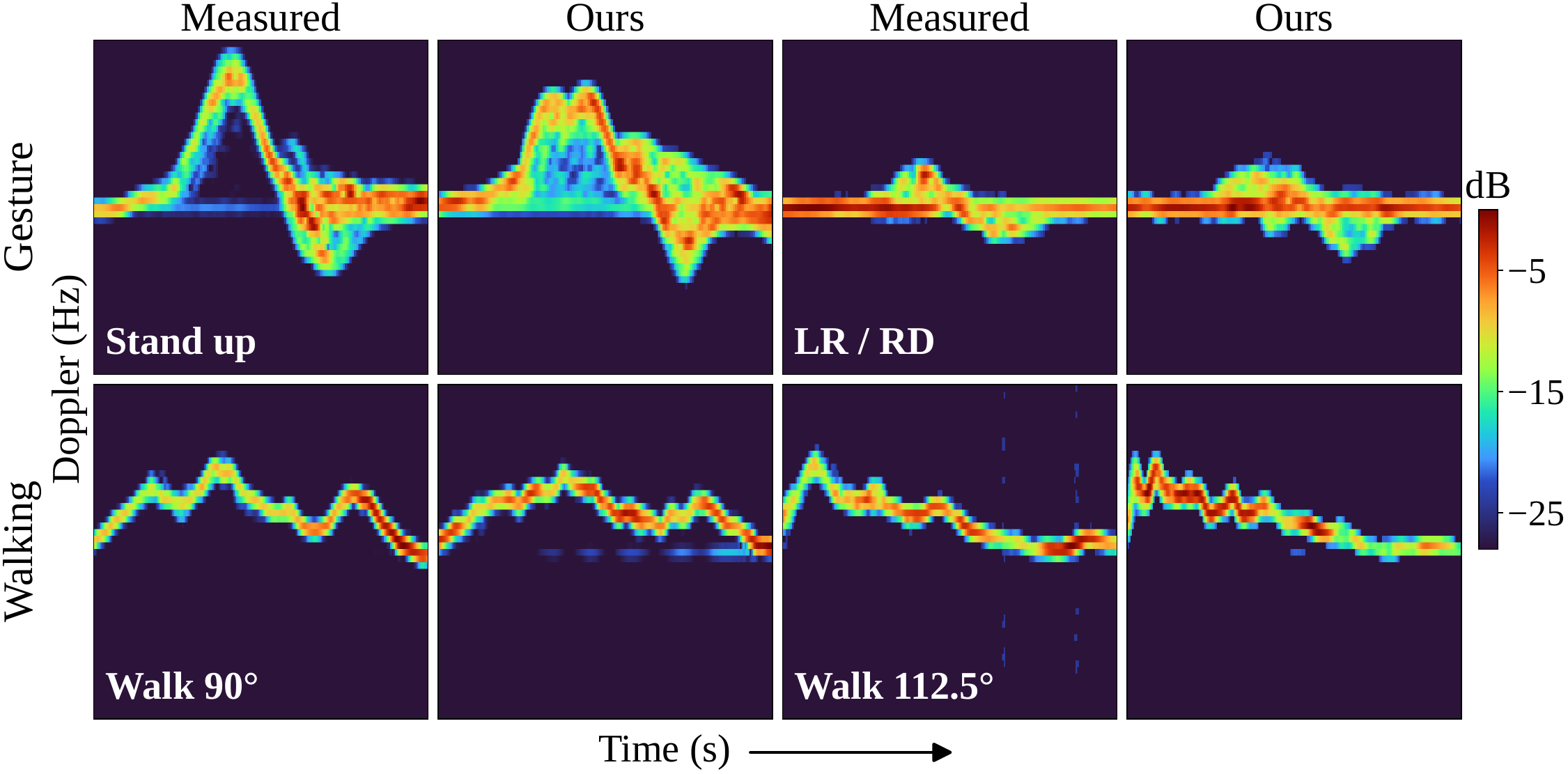}\vspace{-3mm}
\caption{\textbf{Measured and simulated Doppler spectrograms.} Each pair compares real radar data (left) with HumaRadar (right), for gestures (top) and walking (bottom). LR/RD denotes the left hand moving right and the right hand moving down.}\vspace{-3mm}
\label{fig:doppler-comparison}
\end{figure}

We compare HumaRadar with four state-of-the-art radar simulators, including HERMES~\cite{zheng2026hermes}, RF-Genesis~\cite{chen2023rfgenesis}, mmGPE~\cite{xue2023towards}, and HybridSim~\cite{xiong2026hybridsim} on the Walking and Gesture datasets with VV polarization. All methods use the same leave-one-subject-out (LOSO) splits, training on the remaining subjects and testing on the held-out subject in each fold. Table~\ref{tab:simulator-comparison} shows that HumaRadar outperforms the evaluated baselines on all energy and spatial heatmap metrics in both datasets. Relative to the baseline with the lowest reported energy MAE on each dataset, HumaRadar reduces this error by 8.3\,\% on Walking and 16.8\,\% on Gesture. These results show improved agreement in both the location and strength of human reflections, with material parameters that transfer to held-out subjects within each dataset. Figure~\ref{fig:baseline-heatmaps-walking} further reveals two failure modes of prior simulators: spurious  reflection around the body, and inaccurate relative reflection strengths across different body regions. HumaRadar better suppresses these errors while preserving the relative intensity structure. Figure~\ref{fig:doppler-comparison} further illustrates that the simulated signals reproduce the broad Doppler trajectories of walking and gestures, although fine spectral differences remain.

\subsection{Ablation Study}
\label{sec:exp-ablation}
The ablations in Table~\ref{tab:simulator-comparison} examine material calibration, the calibration objective and regional material modeling.

\noindent\textbf{Material calibration.} We first keep the initial material parameters without fitting them to measured radar signals. This lowers all correlation scores and increases energy MAE on both datasets. The consistent improvement after calibration shows that fitting material parameters to real measurements helps reproduce both echo strength and spatial scattering structure.

\noindent\textbf{Regional material modeling.} We replace the 16 regional material models with a single material shared across the whole body. Regional modeling yields clear improvements on Gesture, while the gains on Walking are smaller. This suggests that regional material properties are particularly important for fine-grained motions, such as hand gestures, where accurately modeling local reflections from different body parts becomes more critical.

\noindent\textbf{Heatmap Supervision.} We replace our spatial heatmap and echo energy objective with range--Doppler supervision. Our objective performs better on all six energy and spatial heatmap metrics in both datasets, showing that the choice of supervision matters even when calibrating the same reflection model. The results support using spatially resolved measurements to constrain where reflected energy appears and how strong it is.

\subsection{Four Polarization Evaluation}
\label{sec:exp-quad-validation}
Existing human radar simulators primarily use a single polarization, leaving responses across multiple polarizations largely unexplored. Leveraging the VV, HH, VH, and HV measurements from the NIST testbed, we evaluate HumaRadar across all four polarization channels in Table~\ref{tab:quad-polarimetric}. We use one material model for the whole body to isolate polarization effects from regional material variation.

\noindent\textbf{Accuracy across four polarizations.} HumaRadar achieves strong modeling accuracy beyond the conventional VV channel: the HH response remains broadly comparable to VV and is competitive with prior simulators evaluated on VV. Cross-polarized VH/HV responses are more challenging, showing lower energy and heatmap correlations than co-polarized channels on both datasets. Nevertheless, these results demonstrate that HumaRadar can model all four polarization responses within a unified framework, substantially extending the polarization capability of existing human radar simulators.

\noindent\textbf{Polarization channels for pose estimation.} We further investigate whether incorporating additional polarization channels improves human pose estimation. Using LOSO evaluation, we train a 3D convolutional neural network (CNN) to predict 22 body joints from each radar frame using one, two, or all four polarization channels. As shown in Table~\ref{tab:polarisation-pose}, using all four channels reduces Gesture mean per-joint position error (MPJPE) by 7.3\,\% compared with VV alone, while the Walking performance remains comparable. Different polarization channels capture complementary human scattering patterns, providing additional cues about body motion beyond a single polarization. These cues appear particularly useful for fine-grained localized motions such as hand gestures, whereas the dominant whole-body motion in walking is well captured by VV.

\begin{table}[t]
  \caption{\textbf{Pose estimation with measured polarization channels.} The input is the raw channel impulse response (CIR). Mean per-joint position error (MPJPE) and Procrustes-aligned MPJPE (PA-MPJPE) are reported in cm; lower is better. }\vspace{-3mm}
  \label{tab:polarisation-pose}
  \centering
  \footnotesize
  \setlength{\tabcolsep}{2pt}
  \renewcommand{\arraystretch}{1.15}
  \begin{tabular*}{\linewidth}{@{\extracolsep{\fill}}lcccc@{}}
    \toprule
    & \multicolumn{2}{c}{\textbf{Walking}} & \multicolumn{2}{c}{\textbf{Gesture}}\\
    \cmidrule(lr){2-3}\cmidrule(lr){4-5}
    Channels & MPJPE & PA-MPJPE & MPJPE & PA-MPJPE\\
    \midrule
    1 (VV) & 7.06 & 4.32 & 7.90 & 6.47\\
    2 (VV/HH) & \textbf{7.03} & 4.32 & 7.64 & 6.44\\
    4 (all) & 7.04 & \textbf{4.30} & \textbf{7.32} & \textbf{6.32}\\
    \bottomrule
  \end{tabular*}\vspace{-1mm}
\end{table}

\section{Application of the Radar Simulator}
\label{sec:simulator-application}
\noindent\textbf{(1) Data augmentation.} Scarce measured radar data limit the diversity of body sizes and motions available for training. We use HumaRadar to supplement these measurements with synthetic data. First, Kimodo~\cite{rempe2026kimodo} generates walking motions. We then proportionally scale the human model’s bone lengths to create animated meshes with different heights. HumaRadar simulates their radar signals, yielding additional radar--pose pairs that expose the pose estimator to a broader range of body heights. We test this augmentation using three-fold LOSO evaluation on the Walking dataset. In each fold, we train on measured data from two subjects, either alone or together with the synthetic pairs, and test on measured data from the remaining subject. Each subject is held out once, so the comparison measures whether augmentation helps pose estimation on an unseen person.

Table~\ref{tab:height-augmentation} shows that augmentation reduces MPJPE from 6.94\,cm to 5.94\,cm, a 14.4\,\% reduction, with improvements across all walking sequences. Bone length error also decreases from 1.91\,cm to 1.31\,cm. Together, these results suggest that training with more diverse body heights helps the model recover body dimensions more accurately, contributing to better joint position estimates.

\begin{figure}[t!]
\captionsetup{hypcap=false}
\centering
\includegraphics[width=\linewidth]{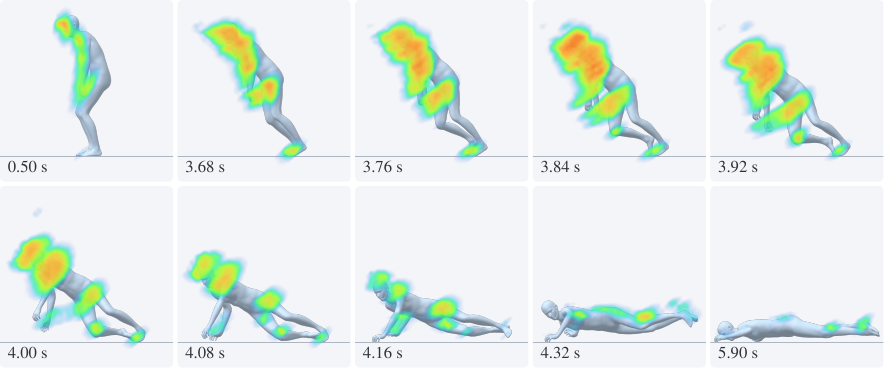}\vspace{-3mm}
\caption{\textbf{Synthetic radar heatmaps of a fall.} Simulated heatmaps are overlaid on generated meshes. Time progresses from left to right across the top row, then the bottom row.}\vspace{-3mm}
\label{fig:synthetic-fall}
\end{figure}

\noindent\textbf{(2) Synthesizing hard-to-capture scenarios.} Some events, such as falls in older adults, are difficult to capture safely. We use NVIDIA's Kimodo~\cite{rempe2026kimodo} to animate a human mesh walking and then falling. HumaRadar converts this motion into radar signals without recording a real fall. Figure~\ref{fig:synthetic-fall} shows bright heatmap regions descending toward the ground, with a weaker response after ground contact in this example. This motion cue illustrates how simulated sequences can support the development of fall detection using radar.

\begin{table}[t!]
  \caption{\textbf{Pose estimation with data augmentation.} The input is the 3D DAS heatmap from the VV channel. Results on the Walking dataset. All errors are in centimeters; lower is better.}\vspace{-3mm}
  \label{tab:height-augmentation}
  \centering
  \footnotesize
  \setlength{\tabcolsep}{2pt}
  \renewcommand{\arraystretch}{1.12}
  \begin{tabular*}{\linewidth}{@{\extracolsep{\fill}}lcccc@{}}
    \toprule
    Training data & MPJPE & PA-MPJPE & Arm joints & Bone length\\
    \midrule
    only measured data & 6.94 & 4.21 & 5.97 & 1.91\\
    With data augmentation & \textbf{5.94} & \textbf{4.18} & \textbf{5.11} & \textbf{1.31}\\
    \bottomrule
  \end{tabular*}\vspace{-1mm}
\end{table}

\vspace{-2mm}
\section{Conclusion}
\label{sec}

HumaRadar provides a differentiable model grounded in measurements of dynamic human mmWave reflections and demonstrates improved prediction of spatial echo energy and radar heatmaps across walking and gesture data. By learning human reflection properties directly from real measurements, HumaRadar can support diverse human motions and downstream sensing model training.

\ifdefined\NISTversion
  \par\bigskip
\else
  \clearpage
\fi
\section*{Large Language Model (LLM) Usage Statement}
We used Claude Opus 5.5 and Fable 5.1 to assist with code development, and GPT-6 to assist with language polishing of the manuscript. The authors take full responsibility for the code, results, and claims presented in this paper.

{
  \small
  \bibliographystyle{ieeenat_fullname}
  \bibliography{references}
}

\clearpage
\appendix
\noindent{\Large\bfseries Appendix\par}\vspace{0.8em}

\renewcommand{\theHequation}{\thesection.\arabic{equation}}
\renewcommand{\theHfigure}{\thesection.\arabic{figure}}
\renewcommand{\theHtable}{\thesection.\arabic{table}}
\renewcommand{\thetable}{\thesection\arabic{table}}
\setcounter{table}{0}
\renewcommand{\thefigure}{\thesection\arabic{figure}}
\setcounter{figure}{0}

\begingroup
\setlength{\textfloatsep}{4pt}
\setlength{\floatsep}{6pt}
\setlength{\intextsep}{4pt}
\setlength{\dbltextfloatsep}{8pt}
\setlength{\dblfloatsep}{6pt}
\captionsetup[table]{skip=2pt}
\captionsetup[figure]{skip=6pt}
\begin{figure}[!b]
  \centering
  \renewcommand{\thefigure}{\getrefnumber{sec:appendix-datasets}\arabic{figure}}
  \renewcommand{\theHfigure}{platform-hardware.\arabic{figure}}
  \includegraphics[width=0.7\linewidth]{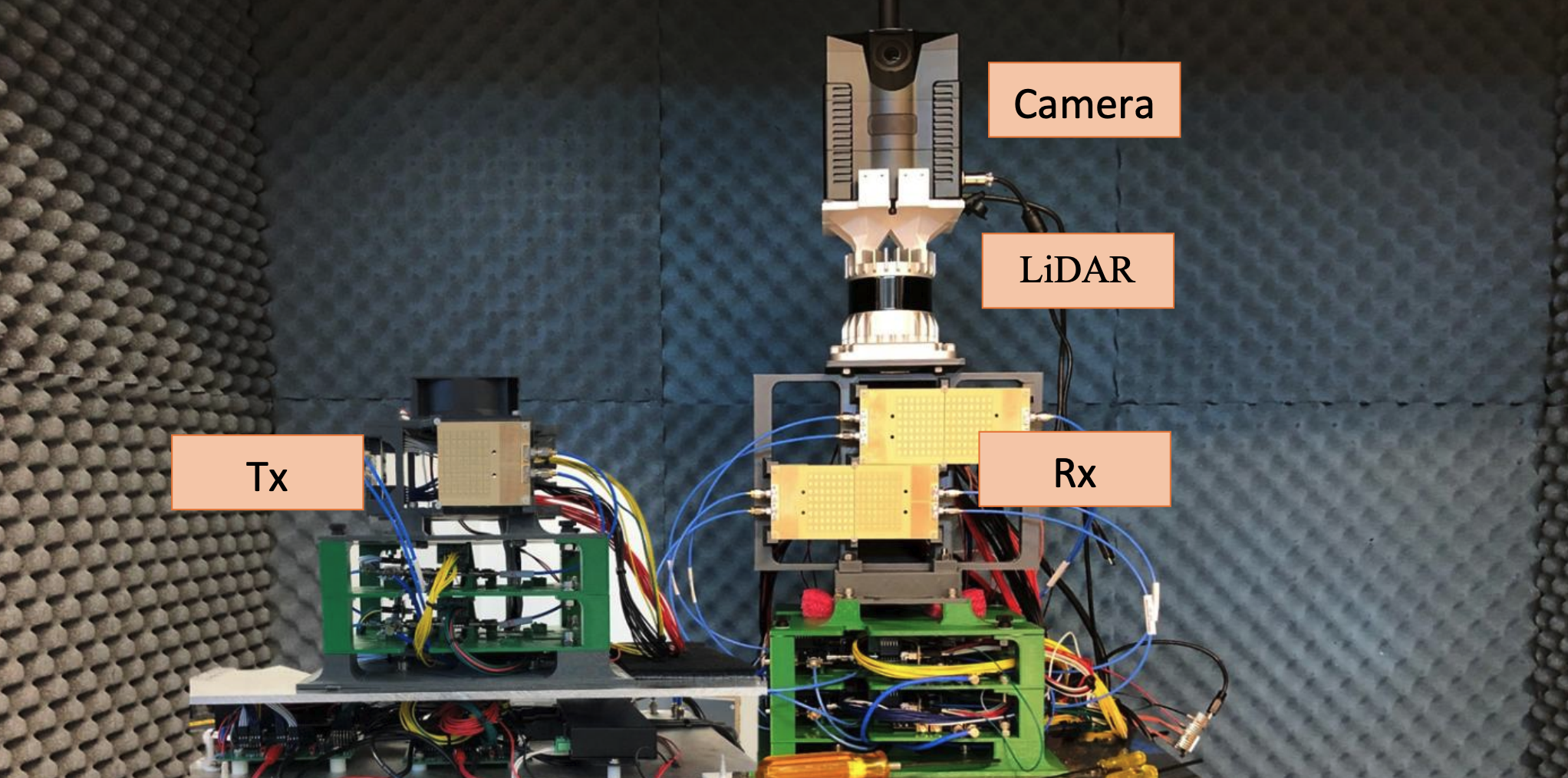}
  \caption{\textbf{Hardware overview of the measurement platform.} The photograph shows the TX, RX, camera, and LiDAR.}
  \label{fig:platform-hardware}
\end{figure}

\noindent\textbf{Overview.} This supplementary material provides additional implementation details, analyses, and validation for HumaRadar. Section~\ref{sec:appendix-datasets} describes the radar platform and datasets, including hardware configuration, dataset contents, and geometric accuracy of the reconstructed human mesh labels. Section~\ref{sec:scattering-lobe-analysis} analyzes the effects of material parameters and illustrates how the surface height parameter $\sigma_h$ controls the energy allocation between specular reflection and diffuse scattering, while the surface slope parameter $m$ controls the angular spread of the diffuse lobe. Section~\ref{sec:music-fb} describes the signal processing steps used to improve the quality of the radar heatmap. Section~\ref{sec:metric-validation} evaluates the proposed energy and spatial heatmap metrics against a reference based only on noise and explains their advantages over conventional image quality metrics. Section~\ref{sec:reflection-model-details} provides the detailed formulation of the human reflection model, including physical optics reflection, roughness attenuation, and diffuse scattering based on microfacets. Finally, Section~\ref{sec:polarization-model} extends the reflection model from the single polarization setting to the four transmit--receive polarization combinations used by our radar platform. We also provide the demo videos for the mmWave human radar simulator in the supplementary materials.

\section{Radar Platform and Datasets}
\label{sec:appendix-datasets}
Existing human sensing datasets pair radar point clouds or raw radar measurements with pose or human mesh annotations~\cite{yang2023mmfi,chen2022mmbody,fan2026m4human,guo2026dghmesh}. However, these datasets use relatively small receive arrays, limiting their spatial resolution and ability to evaluate fine-grained radar simulation. In contrast, the NIST datasets use a substantially larger receive array, providing higher resolution measurements for evaluating simulator fidelity.

\subsection{Platform Hardware}
\label{sec:platform-hardware}

Figure~\ref{fig:platform-hardware} shows the measurement platform developed by NIST, including the radar TX and RX, camera, and LiDAR sensor. The camera and LiDAR are mounted above the receive array and provide the visual and geometric measurements used to construct the human mesh labels.

\begin{figure}[!t]
  \centering
  \includegraphics[width=\linewidth]{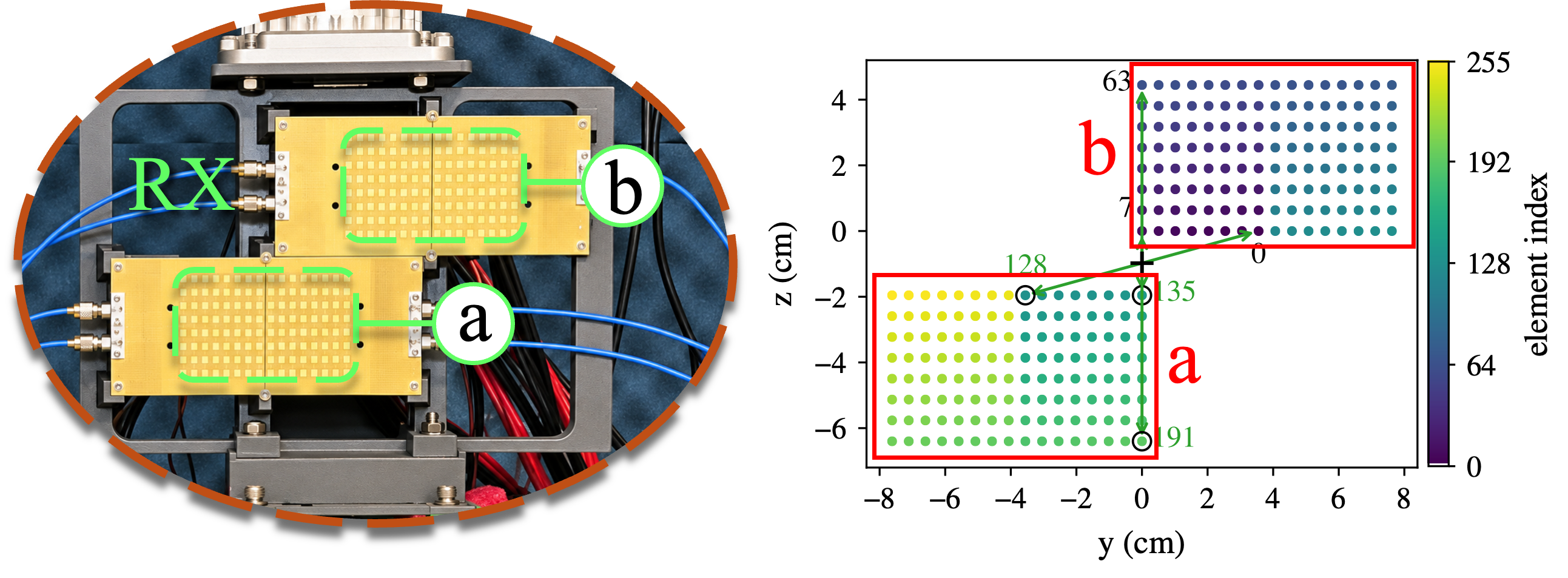}
  \caption{\textbf{256-element receive array.}}
  \label{fig:receive-array}
\end{figure}

\begin{figure*}[t]
\centering
\renewcommand{\thefigure}{\getrefnumber{sec:scattering-lobe-analysis}\arabic{figure}}
\renewcommand{\theHfigure}{scattering-lobe.\arabic{figure}}
\setcounter{figure}{0}
\includegraphics[width=0.98\textwidth]{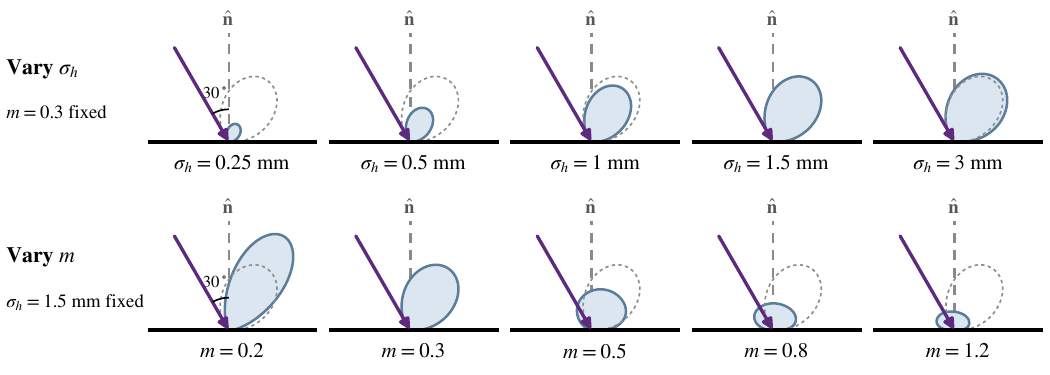}
\captionsetup{hypcap=false}
\caption{\textbf{Diffuse scattering lobes under different material parameters.} Top: varying surface height $\sigma_h$ at fixed slope $m=0.3$. Bottom: varying $m$ at fixed $\sigma_h=1.5\,\mathrm{mm}$. Blue denotes the diffuse lobe, and gray dotted outlines indicate the reference lobe. The incident angle is $30^\circ$.}\vspace{-2mm}
\label{fig:lobe-vs-params}
\end{figure*}

\subsection{Dataset Contents and Size}
\label{sec:dataset-inventory}

Table~\ref{tab:dataset-inventory} summarizes the stored files in both datasets, with storage sizes in gigabytes (GB). Walking contains approximately 116.0\,GB in 152\,828 files, while Gesture contains approximately 563.0\,GB in 248\,892 files. Each dataset includes raw radar responses across four polarization channels, LiDAR scans, camera images, human meshes and keypoints. Walking additionally includes extracted multipath components. Metadata and resources include sensor positions, synchronization tables, supporting resources and documentation. The counts describe the stored files, rather than the mesh--radar pairs used in evaluation.

\begin{table}[ht]
  \centering
  \caption{\textbf{Dataset contents and storage sizes.} Sizes are approximate and reported in gigabytes. A dash indicates that the component is absent.}
  \label{tab:dataset-inventory}
  \small
  \setlength{\tabcolsep}{2pt}
  \begin{tabular*}{\linewidth}{@{\extracolsep{\fill}}lrrrr@{}}
    \toprule
    & \multicolumn{2}{c}{Walking} & \multicolumn{2}{c}{Gesture} \\
    \cmidrule(lr){2-3}\cmidrule(l){4-5}
    Component & Size (GB) & Files & Size (GB) & Files \\
    \midrule
    Raw radar & 103.4 & 54\,000 & 536.0 & 120\,016 \\
    LiDAR & 9.9 & 1447 & 21.9 & 3216 \\
    Camera & 1.9 & 1016 & 3.6 & 1873 \\
    Human meshes & 0.8 & 1003 & 1.4 & 1871 \\
    Keypoints & $<0.01$ & 1003 & $<0.01$ & 1871 \\
    Multipath components & 0.02 & 40\,335 & -- & -- \\
    Metadata/resources & 0.05 & 54\,024 & 0.08 & 120\,045 \\
    \midrule
    \textbf{Total} & \textbf{116.0} & \textbf{152\,828} & \textbf{563.0} & \textbf{248\,892} \\
    \bottomrule
  \end{tabular*}
\end{table}

\subsection{Dataset Label Accuracy}
\label{sec:label-accuracy}

We assess the geometric accuracy of our mesh labels by comparing them with body scans from an Ouster OS0-128 LiDAR. The manufacturer's OS0 datasheet reports range precision as low as $\pm0.8$\,cm (one standard deviation, $\sigma$) under its specified test conditions~\cite{ouster2023os0}. For each mesh frame, we measure the shortest distance from each scanned body point to the surface of the reconstructed human mesh. We report the median and mean distances across all mesh frames, both for the whole body and for individual body regions.

Table~\ref{tab:mesh-label-error} summarizes the results. Walking has a mean surface distance of 1.35\,cm and a median of 1.06\,cm; Gesture has a mean of 1.67\,cm and a median of 0.97\,cm. These results show that the mesh labels closely match the scanned body surfaces in both datasets. The largest mean distance is 2.06\,cm for the legs in Gesture.

\begin{table}[!htb]
  \centering
  \caption{\textbf{Mesh label error relative to LiDAR body scans.} Median and mean point-to-surface distances are reported in centimeters.}
  \label{tab:mesh-label-error}
  \small
  \setlength{\tabcolsep}{3pt}
  \begin{tabular*}{\linewidth}{@{\extracolsep{\fill}}lrrrr@{}}
    \toprule
    & \multicolumn{2}{c}{Walking} & \multicolumn{2}{c}{Gesture} \\
    \cmidrule(lr){2-3}\cmidrule(l){4-5}
    Body region & Median & Mean & Median & Mean \\
    \midrule
    Head                 & 1.09 & 1.37 & 0.95 & 1.35 \\
    Torso                & 0.98 & 1.26 & 0.87 & 1.28 \\
    Arms (incl.\ hands)  & 1.12 & 1.39 & 1.00 & 1.55 \\
    Legs (incl.\ feet)   & 1.09 & 1.40 & 1.04 & 2.06 \\
    \midrule
    \textbf{Whole body} & \textbf{1.06} & \textbf{1.35} & \textbf{0.97} & \textbf{1.67} \\
    \bottomrule
  \end{tabular*}
\end{table}

\section{Effects of Material Parameters}
\label{sec:scattering-lobe-analysis}

Figure~\ref{fig:lobe-vs-params} illustrates the different roles of the two roughness parameters. With $m$ fixed, increasing $\sigma_h$ increases the diffuse energy weight and reduces the specular weight. With $\sigma_h$ fixed, increasing $m$ spreads diffuse scattering over a wider range of angles and lowers the peak. Thus, $\sigma_h$ controls the energy allocation, while $m$ controls the angular spread.

\renewcommand{\thefigure}{\thesection\arabic{figure}}
\setcounter{figure}{0}
\section{Improving Heatmap Image Quality}
\label{sec:music-fb}
\renewcommand{\theequation}{\thesection\arabic{equation}}
\setcounter{equation}{0}
MUSIC is a high-resolution beamforming algorithm for generating radar heatmap images~\cite{schmidt1986multiple}.
To further improve image quality, we apply forward--backward (FB) averaging before the MUSIC subspace estimation~\cite{kwon1989selfinversive}. The idea is to combine the original array data with a conjugated, spatially reversed version. For a centrosymmetric array, this reversal pairs elements at opposite positions about the array center. We average the corresponding covariance matrices as
\begin{equation}
\mathbf R_{\mathrm{FB}}=
\tfrac{1}{2}\big(\mathbf R+\mathbf J\mathbf R^*\mathbf J^{\mathsf T}\big),
\label{eq:music-fb}
\end{equation}
where $\mathbf R$ is the sample covariance matrix, $\mathbf J$ reorders the elements according to these symmetric pairs, and $*$ denotes complex conjugation. The second term is the covariance of the conjugated, reversed data.

\begin{figure}[t!]
\centering
\includegraphics[width=0.90\linewidth]{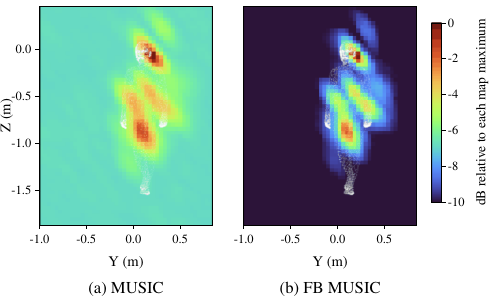}
\caption{\textbf{MUSIC heatmaps with and without forward--backward (FB) averaging.} (a) MUSIC. (b) FB MUSIC with near-field wavefront curvature compensation. Each heatmap is normalized to its own maximum and uses the same color scale.}
\label{fig:music-fb-comparison}
\end{figure}

When the two terms contribute different signal subspace directions, their average can increase the covariance rank and alleviate rank deficiency. We then use $\mathbf R_{\mathrm{FB}}$ for MUSIC subspace estimation to improve the resulting heatmap image quality. We also compensate for near-field wavefront curvature. Details of this compensation and the associated data preprocessing pipeline will be provided in our code release. Figure~\ref{fig:music-fb-comparison} compares MUSIC with FB MUSIC using this compensation. The peak-to-median contrast increases from 6.8\,dB to 10.5\,dB, making the human response more distinct from the surrounding background.
\clearpage
\endgroup
\onecolumn
\noindent\begin{minipage}{\textwidth}
\section{Metric Validation Against Noise}
\label{sec:metric-validation}
\renewcommand{\thetable}{\thesection\arabic{table}}
\setcounter{table}{0}
\renewcommand{\thefigure}{\thesection\arabic{figure}}
\setcounter{figure}{0}

We compare PSNR and SSIM, as used in HybridSim~\cite{xiong2026hybridsim}, with our echo energy and spatial heatmap metrics. Heatmaps are formed using DAS and MUSIC beamforming. Table~\ref{tab:metric-validation} compares HybridSim and mmGPE with an RX noise reference on the same test sequences used in the main paper's cross-subject evaluation, excluding locations outside the recorded delay support.

\medskip
\captionsetup{hypcap=false}
\captionof{table}{\textbf{Comparing simulated human reflections with noise.} The top panel reports PSNR (dB) and SSIM; the bottom panel reports our energy and heatmap metrics. Noise Ref contains RX noise only. A dash indicates an unreported MAE.}
\label{tab:metric-validation}
\medskip
\centering
\footnotesize
\setlength{\tabcolsep}{3pt}
\renewcommand{\arraystretch}{1.2}
\begin{tabular*}{\textwidth}{@{\hspace{4pt}\extracolsep{\fill}}llcccccc@{\hspace{4pt}}}
\toprule
\multicolumn{8}{c}{\textbf{(a) PSNR / SSIM}$\,\uparrow$}\\
\cmidrule(lr){1-8}
Dataset & Method & DAS 3D & DAS front & DAS side & MUSIC 3D & MUSIC front & MUSIC side\\
\midrule
Walking & HybridSim & 16.82 / 0.538 & 14.88 / 0.428 & 16.35 / 0.558 & 33.17 / 0.888 & 29.84 / 0.835 & 29.92 / 0.862\\
 & mmGPE & 16.94 / 0.544 & 14.93 / 0.433 & 16.42 / 0.553 & 25.25 / 0.871 & 23.23 / 0.815 & 23.35 / 0.843\\
 & Noise Ref & 15.59 / 0.433 & 10.67 / 0.256 & 11.40 / 0.348 & 35.40 / 0.911 & 29.92 / 0.851 & 29.42 / 0.851\\
\midrule
Gesture & HybridSim & 16.24 / 0.324 & 12.91 / 0.209 & 15.19 / 0.368 & 35.46 / 0.877 & 30.16 / 0.740 & 31.70 / 0.816\\
 & mmGPE & 14.34 / 0.297 & 11.72 / 0.235 & 13.17 / 0.291 & 17.54 / 0.829 & 16.74 / 0.734 & 16.69 / 0.761\\
 & Noise Ref & 15.34 / 0.269 & 8.72 / 0.063 & 11.85 / 0.151 & 36.74 / 0.912 & 29.69 / 0.811 & 31.01 / 0.819\\
\midrule
\multicolumn{8}{c}{\textbf{(b) Current metrics}}\\
\cmidrule(lr){1-8}
Dataset & Method & Energy corr.$\uparrow$ & MAE (dB)$\downarrow$ & DAS front$\uparrow$ & DAS side$\uparrow$ & MUSIC front$\uparrow$ & MUSIC side$\uparrow$\\
\midrule
Walking & HybridSim & 0.738 & 4.29 & 0.761 & 0.812 & 0.586 & 0.672\\
 & mmGPE & 0.722 & -- & 0.735 & 0.795 & 0.480 & 0.560\\
 & Noise Ref & 0.044 & -- & 0.072 & 0.111 & 0.000 & 0.000\\
\midrule
Gesture & HybridSim & 0.573 & 4.59 & 0.531 & 0.617 & 0.338 & 0.473\\
 & mmGPE & 0.545 & -- & 0.521 & 0.525 & 0.302 & 0.335\\
 & Noise Ref & $-0.013$ & -- & 0.039 & 0.021 & 0.000 & 0.000\\
\bottomrule
\end{tabular*}
\par\medskip
\raggedright\normalsize
Noise can receive PSNR and SSIM scores close to, or even higher than, those of simulated human reflections, especially on MUSIC maps. These metrics therefore cannot reliably distinguish human reflections from the noise floor in these comparisons. In contrast, the correlation metrics in the bottom panel give noise scores near zero and clearly higher scores to both simulation methods, separating them from the noise reference. Figure~\ref{fig:noise-heatmap-comparison} shows examples using DAS and MUSIC heatmaps.
\par\medskip
\centering
\captionsetup{type=figure,hypcap=false}
\begin{subfigure}[t]{0.48\textwidth}
  \centering
  \includegraphics[width=\linewidth]{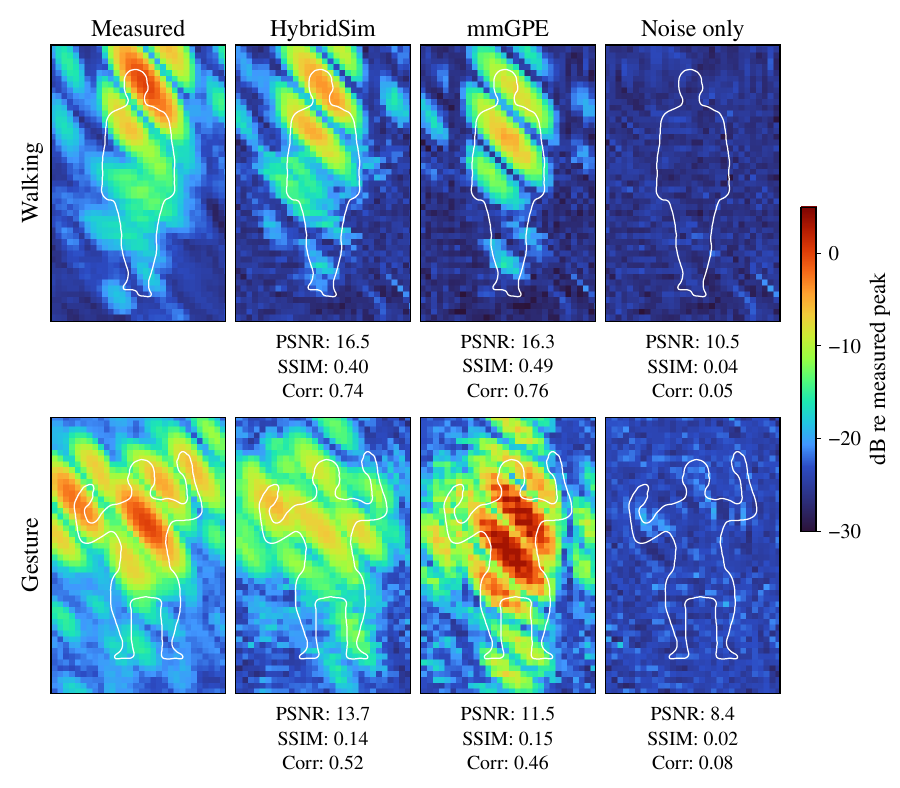}
  \caption{DAS}
  \label{fig:noise-das-comparison}
\end{subfigure}\hfill
\begin{subfigure}[t]{0.48\textwidth}
  \centering
  \includegraphics[width=\linewidth]{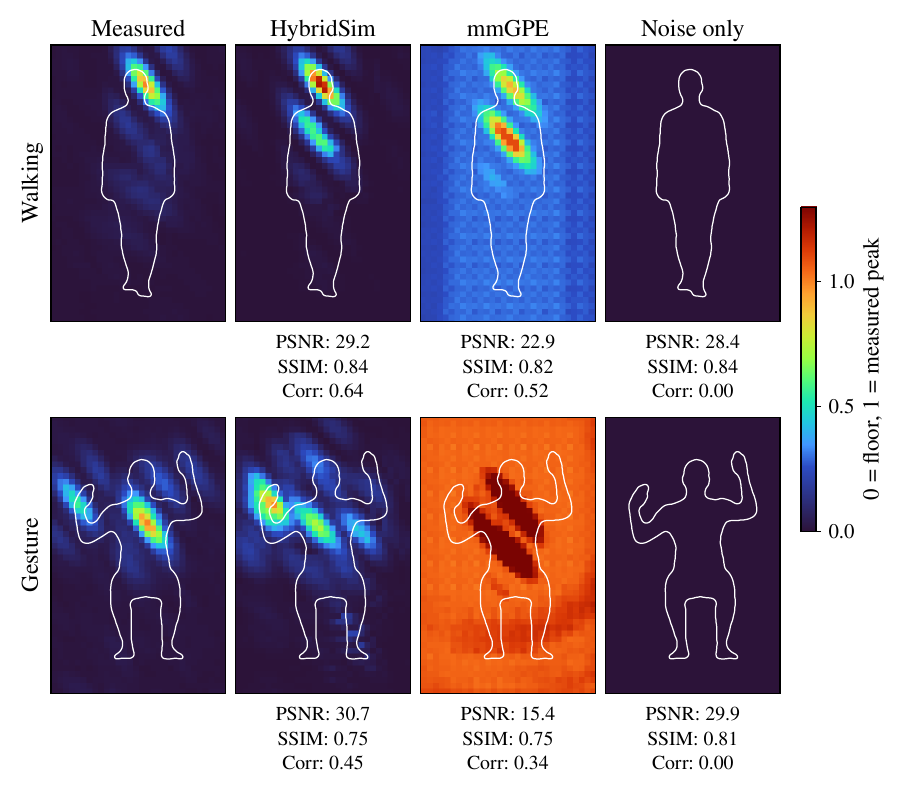}
  \caption{MUSIC}
  \label{fig:noise-music-comparison}
\end{subfigure}
\caption{\textbf{DAS and MUSIC heatmaps compared with noise.} For MUSIC, pure noise can receive PSNR/SSIM scores close to or higher than the simulated heatmaps. Correlation separates simulated human reflections from noise in both examples.}
\label{fig:noise-heatmap-comparison}
\end{minipage}
\par

\twocolumn
\section{Human Reflection Model Details}
\label{sec:reflection-model-details}
\renewcommand{\theequation}{\thesection\arabic{equation}}
\setcounter{equation}{0}

This appendix defines the quantities used in the human reflection model, including the PO response for a smooth surface, roughness attenuation, and diffuse reference power.

\subsection{Physical Optics Reference Response}
\label{sec:po-details}

We use PO~\cite{knott1993radar,balanis2012advanced} to compute the reference response of the body mesh, assuming each patch is locally smooth. Each illuminated patch is locally approximated by a tiny smooth planar surface. The incident and locally reflected fields determine the equivalent surface currents, which radiate toward the RX. Evaluating the contribution at the center of patch $n$ and multiplying by its area gives the complex reference response
\begin{equation}
    a_n^{\mathrm{PO}}
    =
    \frac{
        k\,\Delta A_n\,q_n\,\sqrt{G_{\mathrm{t},n}G_{\mathrm{r},n}}
    }{
        4\pi r_{\mathrm{i},n}r_{\mathrm{s},n}
    }.
    \label{eq:po-reference-response}
\end{equation}
Here, $\Delta A_n$ is the patch area, and $q_n$ is the complex reflection factor describing the strength and phase of the patch response toward the RX. It is determined by the patch orientation, the incident and observation directions, and the material's Fresnel reflection coefficient. The terms $G_{\mathrm{t},n}$ and $G_{\mathrm{r},n}$ are the transmit and receive antenna power gains toward the patch, so $\sqrt{G_{\mathrm{t},n}G_{\mathrm{r},n}}$ gives their combined amplitude factor. The distances $r_{\mathrm{i},n}$ and $r_{\mathrm{s},n}$ are from the TX to the patch and from the patch to the RX, respectively. We define $k=\mathrm{j}\,2\pi/\lambda$, where $\lambda$ is the radar wavelength and $\mathrm{j}$ is the imaginary unit.

During radar signal synthesis, the patch responses are multiplied by their path-dependent propagation phase factors and summed coherently. In our PO model, each body surface patch is approximated as a locally smooth planar surface. Under this approximation, the reflected response is strongest around the specular direction, where the reflection angle equals the incidence angle with respect to the surface normal.

\subsection{Roughness and Scattering Modeling}
\label{sec:roughness-details}

Real human surfaces are not perfectly smooth. Fine variations in surface height introduce phase differences among the reflected fields from different points on a patch, which reduces their coherent specular response. We model these variations using a Gaussian surface height distribution with root-mean-square (RMS) height $\sigma_{h,r}$. For patch $n$ in region $r$, the resulting specular amplitude attenuation factor is~\cite{beckmann1963scattering}

\begin{equation}
\chi_n(\sigma_{h,r})
=
\exp\left[
-\frac{2\pi^2\sigma_{h,r}^2}{\lambda^2}
\left(
\cos\theta_{\mathrm{i},n}+\cos\theta_{\mathrm{s},n}
\right)^2
\right].
\label{eq:roughness-attenuation}
\end{equation}

Here, $\lambda$ is the radar wavelength, and $\theta_{\mathrm{i},n}$ and $\theta_{\mathrm{s},n}$ are the angles from the patch normal toward the TX and RX, respectively. For a perfectly smooth surface, $\sigma_{h,r}=0$ and thus $\chi_n=1$, meaning that no roughness attenuation is applied. As the surface becomes rougher, $\chi_n$ decreases and weakens the coherent specular response while preserving its phase.

Because $\chi_n$ scales the response amplitude, $\chi_n^2$ gives the corresponding specular power weight. We assign the complementary weight $1-\chi_n^2$ to diffuse scattering. Therefore, increasing $\sigma_{h,r}$ gradually shifts the modeled reflected power from the specular component to the diffuse component.

\subsection{Diffuse Reference Power}
\label{sec:diffuse-details}

The roughness model above determines how much reflected power is assigned to diffuse scattering, but not how this power is distributed over outgoing directions. To model this angular distribution, we use the Cook--Torrance microfacet model~\cite{cook1982reflectance}. Each surface patch is treated as a collection of small, locally smooth microfacets with different orientations. Depending on its orientation, each microfacet reflects the incident wave toward a different outgoing direction. The combined contributions of these microfacets form a diffuse scattering lobe.

For patch $n$, the reference power scattered toward the RX is
\begin{equation}
P_n^{\mathrm{micro}}(m_r)
=
\frac{
    \Delta A_n G_{\mathrm{t},n}G_{\mathrm{r},n}
}{
    4r_{\mathrm{i},n}^2r_{\mathrm{s},n}^2
}
F_n D_n(m_r) G_n .
\label{eq:microfacet-power}
\end{equation}

Here, $\Delta A_n$, $G_{\mathrm{t},n}$, $G_{\mathrm{r},n}$, $r_{\mathrm{i},n}$, and $r_{\mathrm{s},n}$ follow the definitions above. The term $F_n$ is the Fresnel power factor, $D_n$ describes the distribution of microfacet orientations, and $G_n$ accounts for shadowing and masking between microfacets.

We model the microfacet orientations using a Beckmann distribution~\cite{beckmann1963scattering,walter2007microfacet}, a classical model widely used to describe electromagnetic reflection from statistically rough surfaces. Since the fine surface geometry is not explicitly known, we represent the unresolved microfacet orientations statistically around the macroscopic patch normal. The Beckmann distribution provides a compact way to describe this orientation spread through the regional surface slope parameter \(m_r\),

\begin{equation}
D_n(m_r)
=
\frac{
\exp\left(-\tan^2\theta_{h,n}/m_r^2\right)
}{
\pi m_r^2\cos^4\theta_{h,n}
}.
\label{eq:beckmann-distribution}
\end{equation}

Here, \(\theta_{h,n}\) is the angle between the patch normal and the microfacet normal required to reflect the incident wave toward the RX. The parameter \(m_r\) controls how broadly these microfacet normals are distributed around the patch normal. A smaller \(m_r\) keeps most microfacets close to the patch normal, producing a narrower scattering lobe near the specular direction. A larger \(m_r\) allows a wider range of microfacet orientations and therefore spreads the reflected energy over a broader range of directions.

\section{Polarization Modeling}
\label{sec:polarization-model}

Polarization describes the direction of the electric field in an electromagnetic wave. The electric field can have V or H polarization. To measure both polarizations, the radar needs antennas that support both V and H at the TX and RX. Many existing human radar systems support only one polarization because of hardware limitations. Our radar platform supports both V- and H-polarized transmission and reception, allowing us to measure four polarization channels.

When a radar wave interacts with the human body, reflection and scattering can change its polarization. For example, if the TX sends a V-polarized wave, the reflected field may contain both V and H components. The V component gives the VV channel, while the H component gives the VH channel. Similarly, H-polarized transmission gives the HH and HV channels. VV and HH are co-polarized channels, while VH and HV are cross-polarized channels.

These four channels provide more information about how the human body reflects radar waves than a single polarization measurement. Therefore, a high-fidelity radar simulator should also model polarization changes. We extend our single polarization reflection model to simulate VV, VH, HV, and HH. This extension includes polarization dependent reflection and an additional depolarization model for polarization changes that are not captured by the surface model.

\subsection{Reflection for Different Polarizations}

We extend the reflection model for a single polarization to four polarization channels. The human geometry, material parameters, and reflection model remain the same. The main difference is that the PO response and microfacet response are calculated separately for different transmit and receive polarizations.

For each transmit polarization, we first compute the reflected electric field using the same PO and microfacet models. We then project the reflected field onto the V and H receive polarization directions to obtain the corresponding polarization responses. For example, when the TX sends a V-polarized wave, the reflected field can contain both V and H components. The V component gives the VV response, while the H component gives the VH response. Therefore, the original PO response for a single polarization \(a_n^{\mathrm{PO}}\) becomes \(a_n^{\mathrm{PO},\mathrm{VV}}\) and \(a_n^{\mathrm{PO},\mathrm{VH}}\) for V-polarized transmission. Similarly, the microfacet reference power \(P_n^{\mathrm{micro}}(m_r)\) becomes \(P_n^{\mathrm{micro},\mathrm{VV}}(m_r)\) and \(P_n^{\mathrm{micro},\mathrm{VH}}(m_r)\). When the TX sends an H-polarized wave, the same process gives the HH and HV responses.

The remaining model is unchanged. For example, the VV specular response is
\begin{equation}
a_n^{\mathrm{spec},\mathrm{VV}}
=
\sqrt{s_r}\,
\chi_n(\sigma_{h,r})
a_n^{\mathrm{PO},\mathrm{VV}},
\end{equation}
and the VV diffuse response is
\begin{equation}
a_n^{\mathrm{diff},\mathrm{VV}}
=
\sqrt{
s_r
\left[1-\chi_n^2(\sigma_{h,r})\right]
P_n^{\mathrm{micro},\mathrm{VV}}(m_r)
}
\mathrm{e}^{\mathrm{j}\phi_n}.
\end{equation}

The total VV response is
\begin{equation}
a_n^{\mathrm{VV}}
=
a_n^{\mathrm{spec},\mathrm{VV}}
+
a_n^{\mathrm{diff},\mathrm{VV}}.
\end{equation}

The VH, HH, and HV channels are calculated in the same way using the PO responses and microfacet reference powers for the corresponding polarization pairs. Thus, all four channels use the same human geometry and material parameters, but different transmit and receive polarization directions.

\subsection{Additional Depolarization}

The reflection model above already produces cross-polarized responses through the surface geometry and microfacet orientations. However, some fine surface structures, such as skin texture, hair, and clothing, are not explicitly represented by the human mesh and may introduce additional polarization changes.

To model this effect, we introduce a depolarization parameter $d$. We first denote the diffuse power of each polarization channel by the squared magnitude of its diffuse response. For example, for the VV channel,
\begin{equation}
P_{\mathrm{diff},n}^{\mathrm{VV}}
=
\left|a_n^{\mathrm{diff},\mathrm{VV}}\right|^2
=
s_r
\left[1-\chi_n^2(\sigma_{h,r})\right]
P_n^{\mathrm{micro},\mathrm{VV}}(m_r).
\label{eq:vv_diffuse_power}
\end{equation}
The diffuse powers of the VH, HH, and HV channels are defined in the same way using their corresponding microfacet reference powers.

For a V-polarized transmitted wave, $d$ controls how much of the VV diffuse power is transferred to the VH channel. For vertical transmission, we write
\begin{subequations}\label{eq:redistribution-v}
\begin{align}
\widetilde{P}_{\mathrm{diff},n}^{\mathrm{VV}}
&=
(1-d)P_{\mathrm{diff},n}^{\mathrm{VV}},
\label{eq:redistribution-vv}\\
\widetilde{P}_{\mathrm{diff},n}^{\mathrm{VH}}
&=
P_{\mathrm{diff},n}^{\mathrm{VH}}
+
dP_{\mathrm{diff},n}^{\mathrm{VV}}.
\label{eq:redistribution-vh}
\end{align}
\end{subequations}

Similarly, for H-polarized transmission,
\begin{subequations}\label{eq:redistribution-h}
\begin{align}
\widetilde{P}_{\mathrm{diff},n}^{\mathrm{HH}}
&=
(1-d)P_{\mathrm{diff},n}^{\mathrm{HH}},
\label{eq:redistribution-hh}\\
\widetilde{P}_{\mathrm{diff},n}^{\mathrm{HV}}
&=
P_{\mathrm{diff},n}^{\mathrm{HV}}
+
dP_{\mathrm{diff},n}^{\mathrm{HH}}.
\label{eq:redistribution-hv}
\end{align}
\end{subequations}

A larger $d$ therefore produces a stronger cross-polarized response. The adjusted diffuse powers are converted back to signal amplitudes before radar signal synthesis. For the evaluation across four polarizations, we use one material model for the whole body fitted to the VV and HH measurements, and calibrate the shared depolarization parameter $d$ using the VH and HV measurements from the training subjects.

\end{document}